\documentclass[10pt,letterpaper]{article}
\providecommand{\MateriaFontPath}{fonts/}
\usepackage{amsmath}
\usepackage[letter,green,titleblock]{materia}
\usepackage{graphicx,booktabs,array}
\usepackage{authblk}
\usepackage[numbers,sort&compress]{natbib}
\usepackage{hyperref}

\newcommand{\QwenSevenDiffering}{6.40\times10^{12}}
\newcommand{\QwenSevenTokens}{24/23}
\newcommand{\QwenSevenPromptTokens}{57}
\newcommand{\QwenSevenLogitErrorPercent}{74.28\%}
\newcommand{\QwenSevenMismatchCount}{15}
\newcommand{\QwenSevenBranchForwards}{47}

\newcommand{\QwenTwentySevenDiffering}{4.74\times10^{13}}
\newcommand{\QwenTwentySevenTokens}{66/64}
\newcommand{\QwenTwentySevenPromptTokens}{40}
\newcommand{\QwenTwentySevenLogitErrorPercent}{1.78\%}
\newcommand{\QwenTwentySevenMismatchCount}{4}
\newcommand{\QwenTwentySevenBranchForwards}{130}

\newcommand{\IFairySmallLogitErrorPercent}{4.32\%}
\newcommand{\IFairySmallMismatchCount}{0}
\newcommand{\IFairySmallBranchForwards}{100}
\newcommand{\IFairySmallBoundRatio}{0.996}
\newcommand{\IFairySmallMacroPercent}{5.533\%}
\newcommand{\IFairySmallFloatDotPercent}{93\%}
\newcommand{\IFairySmallIntegerDotPercent}{1.0\%}

\newcommand{\IFairySmallTotalReductionPercent}{97.2\%}
\newcommand{\IFairySmallDifferingReductionPercent}{96.0\%}
\newcommand{\IFairySmallProjectionErrorPercent}{0.476\%}

\newcommand{\IFairyLargeLogitErrorPercent}{3.98\%}
\newcommand{\IFairyLargeMismatchCount}{4}
\newcommand{\IFairyLargeBranchForwards}{100}
\newcommand{\IFairyLargeBoundRatio}{0.996}
\newcommand{\IFairyLargeMacroPercent}{5.560\%}
\newcommand{\IFairyLargeFloatDotPercent}{93\%}
\newcommand{\IFairyLargeIntegerDotPercent}{1.0\%}
\newcommand{\IFairyLargeChangedTokenCount}{97}

\newcommand{\IFairyLargeTotalReductionPercent}{97.9\%}
\newcommand{\IFairyLargeDifferingReductionPercent}{96.6\%}
\newcommand{\IFairyLargeProjectionErrorPercent}{0.398\%}

\newcommand{\QuipLogitErrorPercent}{0.58\%}
\newcommand{\QuipMismatchCount}{0}
\newcommand{\QuipBranchForwards}{100}
\newcommand{\QuipBoundRatio}{0.9995}
\newcommand{\QuipMacroPercent}{5.139\%}
\newcommand{\QuipFloatDotPercent}{94\%}
\newcommand{\QuipIntegerDotPercent}{0.7\%}

\newcommand{\QuipTotalReductionPercent}{95.5\%}
\newcommand{\QuipDifferingReductionPercent}{94.0\%}
\newcommand{\QuipProjectionErrorPercent}{0.0052\%}
\newcommand{\StorageSeconds}{3600}
\newcommand{\TargetVisibility}{0.9}
\newcommand{\TargetVisibilityPercent}{90\%}
\newcommand{\QwenLifetimeSeconds}{8.10\times10^{17}}
\newcommand{\QwenLifetimeBillionYears}{26}
\newcommand{\UniverseAgeBillionYears}{13.8}
\newcommand{\LifetimeUniverseRatio}{1.9}
\newcommand{\UniverseCrossoverMinutes}{32}
\newcommand{\QuantizedTokenLimit}{50}

\materiametadata{Thinking Needs Forgetting: A Quantum Language Model Cannot Afford To}{Zijian Zhang, Varinia Bernales, Al\'an Aspuru-Guzik}{Wigner's friend as a language model}

\newcommand{\ket}[1]{\lvert #1\rangle}
\newcommand{\braket}[2]{\langle #1\vert #2\rangle}

\newcommand{\addressCHEM}{Department of Chemistry, University of Toronto, 80 St.\ George St., Toronto, ON M5S 3H6, Canada}
\newcommand{\addressAC}{Acceleration Consortium, 700 University Ave., Toronto, ON M7A 2S4, Canada}
\newcommand{\addressCS}{Department of Computer Science, University of Toronto, 40 St George St., Toronto, ON M5S 2E4, Canada}
\newcommand{\addressVECTOR}{Vector Institute for Artificial Intelligence, W1140-108 College St., Schwartz Reisman Innovation Campus, Toronto, ON M5G 0C6, Canada}
\newcommand{\addressMSE}{Department of Materials Science \& Engineering, University of Toronto, 184 College St., Toronto, ON M5S 3E4, Canada}
\newcommand{\addressCHEMENG}{Department of Chemical Engineering \& Applied Chemistry, University of Toronto, 200 College St., Toronto, ON M5S 3E5, Canada}
\newcommand{\addressMEDICALSCI}{Institute of Medical Science, 1 King's College Circle, Medical Sciences Building, Room 2374, Toronto, ON M5S 1A8, Canada}
\newcommand{\addressCIFAR}{Canadian Institute for Advanced Research (CIFAR), 661 University Ave., Toronto, ON M5G 1M1, Canada}
\newcommand{\addressNVIDIA}{NVIDIA, 431 King St W \#6th, Toronto, ON M5V 1K4, Canada}

\begin{document}

\title{Thinking Needs Forgetting:\texorpdfstring{\\}{ } A Quantum Language Model Cannot Afford To}

\author[1,7,9]{Zijian Zhang}

\author[1,2,3,*]{Varinia Bernales}

\author[1,2,3,4,5,6,7,8,9,*]{Al\'an Aspuru-Guzik}
\affil[1]{\addressCS}
\affil[2]{\addressCHEM}
\affil[3]{\addressAC}
\affil[4]{\addressMSE}
\affil[5]{\addressCHEMENG}
\affil[6]{\addressMEDICALSCI}
\affil[7]{\addressVECTOR}
\affil[8]{\addressCIFAR}
\affil[9]{\addressNVIDIA}
\affil[*]{Corresponding authors: varinia@bernales.org, alan@aspuru.com}

\date{November 28, 2026}
\fancyhead[L]{\sffamily\fontsize{8}{10}\selectfont Thinking needs forgetting}
\fancyhead[R]{\sffamily\fontsize{8}{10}\selectfont Zhang, Bernales and Aspuru-Guzik}

\makeatletter
\twocolumn[{\begin{@twocolumnfalse}
\maketitle
\begin{abstract}
Everett's many-worlds interpretation describes observers with definite measurement records within a globally coherent quantum state. Wigner's friend asks what it would take for an outside observer to reveal interference between such branches. We make the question concrete by taking the friend to be a language model, which reasons about her measurement, and by representing her inference as a reversible quantum computation. For the 7- and 27-billion-parameter Qwen models, the implementations we study leave different records on trillions of auxiliary qubits in the two outcome branches. Recovering interference requires coherent control of these qubits. If each unprotected qubit relaxes independently, the interference visibility falls exponentially with the number of qubits whose records differ. Holding the 27B model's record unchanged for one hour while keeping $\TargetVisibilityPercent$ of the ideal visibility would require a qubit relaxation time of about $\QwenLifetimeBillionYears$ billion years, about twice the age of the Universe.
Such a language model is an example of an agent that reasons about its measurement and meets a collapse-like measurement event in a coherent world, and the counts make that event quantitative, setting how fast the recoverable interference decays and how long the records must be held coherent.
\end{abstract}
\vspace{1.2em}
\end{@twocolumnfalse}}]
\makeatother

\begin{flushright}
\emph{\ldots donde todav\'ia los hombres pod\'ian dormir y recordar.}\\
Gabriel Garc\'ia M\'arquez, \emph{Cien A\~nos de Soledad} (1967)
\end{flushright}

In Gabriel Garc\'ia M\'arquez's novel \emph{Cien A\~nos de Soledad (One Hundred Years of Solitude)}~\cite{garciamarquez1967cien}, a plague of insomnia comes to the town of Macondo, and with the insomnia comes forgetting. First the memories of childhood go, then the names and the notion of things, then the identity of people. Aureliano writes on each thing its name, and when names are not enough, the labels say what each thing is for. Jos\'e Arcadio Buend\'ia wants more. He sets out to build a memory machine, a spinning dictionary turned with a crank, so that a person could go over every morning the whole of the knowledge acquired in a life. He has written some fourteen thousand cards when Melqu\'iades returns, from a world where people can still sleep and remember, and cures the town. The machine answers forgetting by keeping everything, and it must turn through all of it before the day can begin. A mind that had to do the same would have little of the day left to think.

Quantum mechanics imposes that machine on any system it describes in full. Unitary evolution is reversible, and a reversible process cannot erase: every value that an ordinary computer overwrites, a unitary one must carry forward. For most systems nobody notices, because the record escapes into an environment that no one tracks. Wigner's friend is the exception. The thought experiment requires an observer who reasons about a measurement outcome while an outside party keeps the whole laboratory in superposition, and that is possible only if every trace of the reasoning is kept and controlled. Here we take the friend to be a large language model, a reasoner whose every arithmetic step is known, and we ask of her the question that José Arcadio Buendía's machine poses. How much must she remember, and for how long must her hardware hold that memory coherent?

Quantum theory's measurement problem begins with a mismatch between Schrödinger evolution and the definite outcomes reported by a measurement device. In the Copenhagen tradition, the device and its outcome are described in classical terms, and the experimental context and where the quantum--classical cut is placed play a central role \cite{Bohr1928}. Von Neumann made the tension explicit by separating unitary evolution from the projection that represents a definite result \cite{vonNeumann1932}.

Everett's relative-state formulation includes the observer in a universally unitary description: each measurement outcome is correlated with an observer state that carries a definite record \cite{Everett1957}. In the many-worlds interpretation, these outcome-relative observer states coexist as branches of the global quantum state \cite{DeWitt1970}.
Wigner's friend thought experiment of 1961 brings these two views into one laboratory \cite{Wigner1961}. A friend inside a closed laboratory makes a measurement, for instance whether a flash appears, while Wigner waits outside. For the friend, the result is definite as soon as she sees it. For Wigner, who has not yet asked, quantum mechanics describes the friend, the measurement device, and the measured system by one coherent state until she reports the result \cite{BaumannBrukner2019,Bong2020}. Wigner used this asymmetry to argue that an observer with a consciousness plays a role that an inanimate measuring device does not. Recent no-go theorems show that extending these observer-relative descriptions imposes nontrivial constraints \cite{FrauchigerRenner2018,Brukner2018}.

The gap is sharpest when the quantum description reaches an intelligent observer. The same microscopic laws apply to the observer, yet the observer understands a measurement as one definite event and reasons from it. Does the act of reasoning change the physical state and induce collapse, or can a unitary description accommodate both the reasoning and the definite record? Wiseman, Cavalcanti, and Rieffel proposed to test the question with a human-level artificial intelligence, run on a quantum computer, as Wigner's friend \cite{Wiseman2023}. \citet{LauxCavalcanti2026} implemented simple reversible agents on quantum hardware, but their intelligence is not comparable to that of humans. What physical resources would a friend with more advanced reasoning abilities require?

To answer it, we let large language models act as Wigner's friend, because recent work has shown that they can process quantum-mechanical descriptions and reason about experimental outcomes \cite{Alexeev2025AIQuantum,Arlt2026MetaDesign,Gustin2026AgenteCuantico,Zhang2026AgenteForjador,Cao2026QCalEval,Cao2025Automating,Guo2026VerifiedAutonomy}. We implement their inference by unitary evolution. The computation is not itself reversible, and making it reversible requires auxiliary qubits, or ancillas, that remain part of the global quantum state.

\begin{figure*}[t]
\centering
\includegraphics[width=\textwidth,alt={Diagram. Inside the laboratory, the friend interacts with the system S through U_F and writes an inference record and a belief, up or down, in each branch. Wigner interacts with the laboratory through U_W and writes his own record, coherent or classical. The environment E lies outside.}]{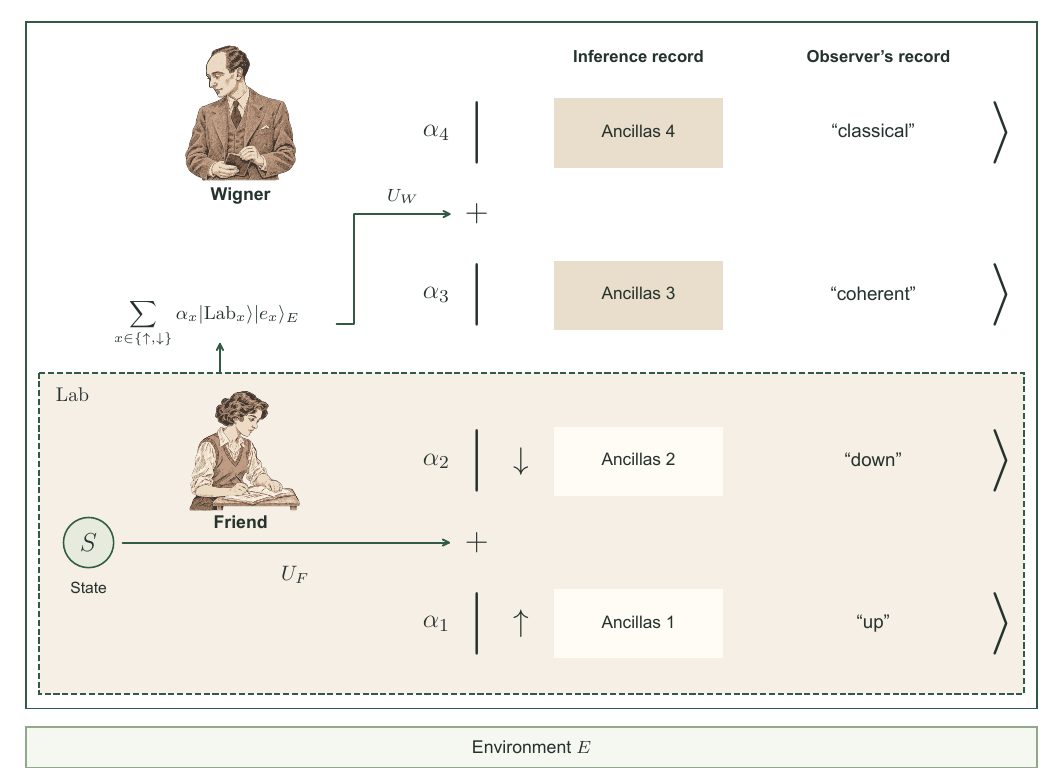}
\caption{Two unitary observer interactions. Inside the laboratory (shaded, dashed box), the friend interacts with the measured system $S$ through $U_F$. In the spin-up branch, of amplitude $\alpha_1$ ($\alpha_\uparrow$ in Eq.~\eqref{eq:initial}), and the spin-down branch, of amplitude $\alpha_2$ ($\alpha_\downarrow$), she writes an inference record (Ancillas~1, Ancillas~2) and her observer's record, her belief state (``up'', ``down''), which produce the laboratory states $\ket{\mathrm{Lab}_x}$ of $\sum_x\alpha_x\ket{\mathrm{Lab}_x}\ket{e_x}_E$. Wigner interacts with the complete laboratory through $U_W$ and writes his own inference record and observer's record, ``coherent'' or ``classical'', in his branches of amplitudes $\alpha_3$ and $\alpha_4$. These words are the records of his test, not a single-shot identification of the laboratory's state. The numbers on the ancilla boxes name the records and are not qubit counts. The environment $E$ may carry which-branch information in $\ket{e_x}_E$, and the overlap of these states limits the interference Wigner can recover from the laboratory alone. The portraits are illustrative: the friend studied here is a reversibly implemented language model.}
\label{fig:main}
\end{figure*}

We ask how Wigner can reveal interference between the laboratory branches. We first define the friend's unitary evolution and derive the law that governs his test. For unencoded records under independent amplitude damping, the energy relaxation of each qubit, the visibility of the interference he could reveal decays exponentially in the number of qubits whose records differ between the branches (Eq.~\eqref{eq:binary-recovery}), so the relaxation time $T_1$ that a target visibility requires grows linearly with that number at fixed storage time (Eq.~\eqref{eq:t1threshold}). We then count the branch-dependent arithmetic registers of a few language models of up to 27 billion parameters. These inferences generate enough ancilla qubits to make the coherence test impossible in practice for unencoded records under this storage model. The result is a collapse-like phenomenon in a coherent world.

\paragraph{The friend as a unitary evolution.---}
In our setup (Figure~\ref{fig:main}), $S$ is the measured system, $x\in\{\uparrow,\downarrow\}$ labels the outcomes, and $E$ denotes the environment. Before the system interacts with the friend, the joint state of $S$ and $E$ is
\begin{equation}
 \ket{\psi_{\rm in}}_{SE}=\sum_x\alpha_x\ket{x}_S\ket{e_x}_E.
 \label{eq:initial}
\end{equation}
We define knowing an outcome as writing the corresponding belief state, the friend's answer for that outcome, into her output register $O$. The unitary $U_F$ describes the interaction of $S$ with the friend, including the measurement and the reasoning through which this belief state is formed. We denote Wigner's subsequent unitary interaction with the complete laboratory $SAO$ by $U_W$, where $A$ is the friend's ancilla register defined in Eq.~\eqref{eq:friend-unitary}.

A language model can carry out the friend's reasoning. Language-model inference can be compiled into Boolean circuits, so a unitary version is made by replacing the irreversible gates with reversible ones and ancilla qubits (Appendix~\ref{app:compiler}). The complete measurement interaction is
\begin{equation}
 U_F\ket{x}_S\ket{0}_A\ket{0}_O
 =\ket{x}_S\ket{a_x}_A\ket{o_x}_O
 \equiv\ket{\mathrm{Lab}_x},
 \label{eq:friend-unitary}
\end{equation}
where $a_x$ contains the measurement record, its prompt encoding, and the ancillary activations and arithmetic intermediates, and $o_x=f(x)$ is the output bit string of the fixed trained model. The state $\ket{o_x}_O$ is the friend's belief state for outcome $x$. Acting on the superposed input, $U_F$ leaves $E$ unchanged and produces
\begin{equation}
 \ket{\Psi}
 =\sum_{x\in\{\uparrow,\downarrow\}}\alpha_x\ket{\mathrm{Lab}_x}\ket{e_x}_E.
 \label{eq:global}
\end{equation}
The friend has a definite belief in each branch. The laboratory's reduced state is a pure coherent superposition when $|\braket{e_\uparrow}{e_\downarrow}|=1$, a classical mixture when $\braket{e_\uparrow}{e_\downarrow}=0$, and partially coherent otherwise.

Wigner tests coherence between the two laboratory branches through an interference measurement on $SAO$. This test requires $\braket{e_\uparrow}{e_\downarrow}\ne0$. Let $r_x=a_x\mathbin{\Vert}o_x$ be the combined ancilla and output record of length $N_{\rm rec}$. The Hamming distance
\begin{equation}
 d_{\uparrow\downarrow}=\sum_{j=1}^{N_{\rm rec}}\mathbf 1[r_{\uparrow,j}\ne r_{\downarrow,j}]
 \label{eq:distance}
\end{equation}
counts the differing positions in $AO$ that a coherence test must access, in addition to $S$ (Appendix~\ref{app:coherence-necessity}). Coupling these positions to uncontrolled degrees of freedom transfers which-branch information into the environment and reduces the recoverable interference. This count depends on how the registers represent the values, and it is not a universal lower bound on gate complexity. The reported counts omit the prompt registers, final logits, and output tokens (Appendix~\ref{app:compiler}); including these few registers could only increase $d_{\uparrow\downarrow}$.

The requirement that the test act on all $d_{\uparrow\downarrow}$ differing positions is consistent with a general result of Aaronson, Atia, and Susskind, who prove that distinguishing the superpositions $(\ket{\mathrm{Lab}_\uparrow}\pm\ket{\mathrm{Lab}_\downarrow})/\sqrt2$, as an interference test between the two laboratory states does, has the same circuit complexity, up to constant factors, as coherently swapping the two states \cite{AaronsonAtiaSusskind2020}. The discrimination is statistical and requires repetitions or an ensemble.

\paragraph{Decoherence and the exponential visibility law.---}
Suppose the environment starts in the same state for both branches, $\ket{e_\uparrow}_E=\ket{e_\downarrow}_E$, the measurement and inference gates are ideal, and the measured system $S$ is protected. Each friend-record qubit undergoes independent amplitude damping with $\gamma=1/T_1$ \cite{Krantz2019} over the interval $t$ between the creation of the records and Wigner's interference test. Consider one differing position, which stores $\ket{1}$ in branch $\uparrow$ and $\ket{0}$ in branch $\downarrow$ and is coupled to a vacuum environmental mode $\ket{0}_E$:
\begin{align}
 \ket{0}\ket{0}_E&\to\ket{0}\ket{0}_E,\notag\\
 \ket{1}\ket{0}_E&\to e^{-\gamma t/2}\ket{1}\ket{0}_E
 +\sqrt{1-e^{-\gamma t}}\,\ket{0}\ket{1}_E .
 \label{eq:ampdamp}
\end{align}
Only the component in which the excitation has not jumped shares the environmental state $\ket{0}_E$ with branch $\downarrow$, and it contributes a coherence factor $e^{-\gamma t/2}$. The jump component is tagged by the orthogonal state $\ket{1}_E$ and contributes no interference after tracing out $E$. Positions where the records agree evolve identically on both branches and add no which-branch information. The factors of the $d_{\uparrow\downarrow}$ independent channels therefore multiply, and the recovered interference visibility is
\begin{equation}
 \mathcal V_{\rm rec}
 =2|\alpha_\uparrow\alpha_\downarrow|\,e^{-\gamma t d_{\uparrow\downarrow}/2}.
 \label{eq:binary-recovery}
\end{equation}
We express visibility targets as a fraction $V_*$ of the noiseless value $2|\alpha_\uparrow\alpha_\downarrow|$.
The two branches can be identical in every behaviour of the friend, including her output and next-token distribution, while this visibility decays exponentially in the number of distinguishing ancillas. Wigner loses the interference he can recover, not the global coherence. The joint state of laboratory and environment remains pure, but reversing the leakage requires coherent control of every environmental register the records have touched, which enlarges the support of $U_W$ from the friend's ancillas into the laboratory's surroundings. A unitary recoding can concentrate the distinction between two known records onto fewer qubits, but it requires coherent access to all $d_{\uparrow\downarrow}$ original positions, so the exposure moves from storage into the recoding dynamics.

For the coherent-storage scenario of Eq.~\eqref{eq:binary-recovery}, a target relative visibility $0<V_*<1$ for Wigner's interference test requires
\begin{equation}
 T_1\ge\frac{d_{\uparrow\downarrow}\,t}{2\ln(1/V_*)}.
 \label{eq:t1threshold}
\end{equation}
The required relaxation time is proportional to the number of distinguishing ancillas $d_{\uparrow\downarrow}$ for a fixed storage interval. The quantity that matters for Wigner's test is therefore the difference between the two inference histories, not the model's parameter count or its visible answer.

\paragraph{Counting the friend's distinguishing ancillas.---}
To estimate how large the records of a friend who reasons about her measurement are, we first study reversible implementations of the floating-point models Qwen2.5-7B-Instruct \cite{QwenTeam2024Qwen25} and Qwen3.8-27B \cite{QwenTeam2026Qwen38}. Each model gets the same user-level instruction, and only the observed readout changes, spin up or spin down. The prompt casts the model as an experimentalist who has just read the measurement outcome and asks it to describe its thoughts in about 50 words. Both models use a key--value (KV) cache, and each branch continues to its own end token.

We represent inference as a register program of integer and floating-point operations (add, multiply, divide, square root, exponential, SiLU \cite{Elfwing2018,Ramachandran2017}). OpenQASM 3.0 circuits validate individual reversible operators and small compositions \cite{Cross2022OpenQASM}. Retained arithmetic registers occupy ancilla qubits within $A$, with one qubit per bit of the stored value. In these floating-point implementations, dot products retain every product and partial sum in a fresh register. Every other floating-point operation retains only its output word (Appendix~\ref{app:compiler}). We compare the stored bit patterns in the spin-up and spin-down runs to obtain $d_{\uparrow\downarrow}$. Appendix~\ref{app:compiler} specifies the implementations and counting conventions. Appendix~\ref{app:prompts} gives the decoded outputs. Each cached key, value, and recurrent state is counted in the pass that writes it, so excluding the incoming cache only avoids counting it twice.

\begin{figure*}[t]
\centering
\includegraphics[width=\textwidth,alt={Two line plots of arithmetic ancilla qubits against generation step, for Qwen2.5-7B and Qwen3.8-27B. In each, a solid line for the total per branch and a lower dashed line for the differing records rise with the step.}]{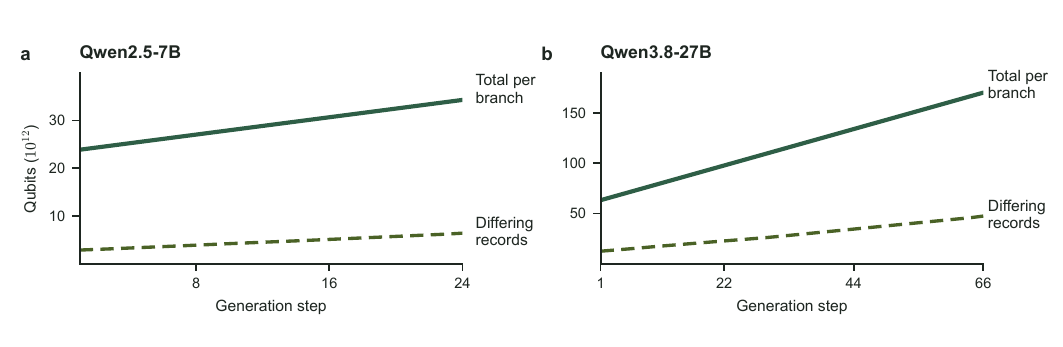}
\caption{Arithmetic ancilla qubits accumulated during inference, in units of $10^{12}$ qubits, against the generation step, for (a) Qwen2.5-7B and (b) Qwen3.8-27B. The solid line is the total per branch. The spin-up and spin-down totals coincide because both branches allocate the same registers, so one line shows both, and it is not their sum. The dashed line counts the qubits whose records differ between the branches. Each branch completes its own inference. Appendix~\ref{app:compiler} gives the execution and counting conventions.}
\label{fig:active-ancilla}
\end{figure*}

In both Qwen models, the spin-up and spin-down branches produce the same first token, yet their scalar arithmetic histories already differ. Over the complete paired trajectories, $\QwenSevenDiffering$ register bits differ for Qwen 7B and $\QwenTwentySevenDiffering$ for Qwen 27B. Figure~\ref{fig:active-ancilla} shows how these records accumulate during inference. The counted trajectories belong to the specified reversible finite-bit realization and can differ from native model generation. For 7B, the counted and native next tokens differ at \QwenSevenMismatchCount{} of the \QwenSevenBranchForwards{} branch-steps and the final logits deviate by up to $\QwenSevenLogitErrorPercent$, mainly because of the bfloat16 rounding of attention scores, so the storage estimate below uses the 27B run. For 27B, the counted and native next tokens differ at \QwenTwentySevenMismatchCount{} of the \QwenTwentySevenBranchForwards{} branch-steps, and the final logits deviate by at most $\QwenTwentySevenLogitErrorPercent$. Appendix~\ref{app:compiler} reports the numerical validation.

For the 27B trajectory, preserving the target interference visibility for one hour would require a single-qubit relaxation time $T_1$ of cosmological length. Suppose its $d_{\uparrow\downarrow}=\QwenTwentySevenDiffering$ differing arithmetic ancilla qubits remain in their unencoded registers for one hour after inference, without uncomputation or recoding, and Wigner requires at least $\TargetVisibilityPercent$ of the ideal visibility ($V_*=\TargetVisibility$) to establish coherence. With independent amplitude damping as in Eq.~\eqref{eq:binary-recovery}, Eq.~\eqref{eq:t1threshold} gives
\begin{equation}
 T_1^{(27\mathrm{B})}
 \ge \frac{d_{\uparrow\downarrow}(\StorageSeconds~\mathrm{s})}{2\ln(1/\TargetVisibility)}
 =\QwenLifetimeSeconds~\mathrm{s}.
\label{eq:qwen27-lifetime}
\end{equation}
This relaxation time is about $\LifetimeUniverseRatio$ times the age of the Universe, $\UniverseAgeBillionYears$ billion years in the Planck baseline cosmology \cite{Planck2020CosmologicalParameters}. At the same visibility target, the threshold passes the age of the Universe after about $\UniverseCrossoverMinutes$ minutes of storage. The threshold is proportional to the storage time, so a shorter delay before Wigner's test lowers it in proportion. The estimate applies only to the stated implementation and storage model.

These large floating-point histories raise the question whether quantized models allow cheaper reversible arithmetic. We therefore study iFairy 700M and 1.3B \cite{Wang2025iFairy}, complex-valued language models whose projection weights are each one of $\pm1$ and $\pm i$, and QuIP\# 7B \cite{Tseng2024QuipSharp}, the 2-bit quantization of Llama-2-7B \cite{Touvron2023Llama2}, using the same spin-readout instruction and KV-cached generation. We count a fixed \QuantizedTokenLimit{}-token window for each branch because these models do not stop naturally. Their structured weights allow integer implementations of the projection dots. For both iFairy models, we use INT8 activations and reversible in-place INT32 accumulation. For QuIP\# 7B, we encode FP16 activations exactly as fixed-point integers and use in-place INT64 accumulation. Each projection dot keeps its final accumulator, input encodings, and rounded output instead of a history of products and partial sums. The output projection and the attention products remain floating-point dots that store their full histories.

Compared with floating-point reference implementations that store all FP32 products and partial sums, in-place integer accumulation reduces the total arithmetic ancilla qubits by \IFairySmallTotalReductionPercent{} for iFairy 700M and \IFairyLargeTotalReductionPercent{} for iFairy 1.3B, and the differing qubits by \IFairySmallDifferingReductionPercent{} for iFairy 700M and \IFairyLargeDifferingReductionPercent{} for iFairy 1.3B. For QuIP\# 7B, it reduces the total by \QuipTotalReductionPercent{} and the differing qubits by \QuipDifferingReductionPercent{}. After this reduction, the remaining floating-point dots hold \IFairySmallFloatDotPercent{} of the total arithmetic ancilla qubits for iFairy 700M, \IFairyLargeFloatDotPercent{} for iFairy 1.3B and \QuipFloatDotPercent{} for QuIP\# 7B, and the integer projections hold \IFairySmallIntegerDotPercent{} for iFairy 700M, \IFairyLargeIntegerDotPercent{} for iFairy 1.3B and \QuipIntegerDotPercent{} for QuIP\# 7B. Total counts depend only on tensor shapes, but differing counts also depend on the generated tokens. The iFairy 1.3B integer and floating-point trajectories diverge early, so its differing-qubit reduction compares two different generations. Appendix~\ref{app:compiler} reports the floating-point reference counts, numerical deviations, and token comparisons. Table~\ref{tab:inference-ancillas} compares the resulting counts with the Qwen floating-point implementations.

\begin{table}[t]
\centering
\caption{Arithmetic ancilla qubits that hold inference records. The token column lists spin-up/spin-down lengths. Differing qubits compare the two branches' records.}
\label{tab:inference-ancillas}
\setlength{\doublerulesep}{0.6pt}
\begin{tabular}{@{}lccc@{}}
\toprule
\textrm{Model} & \textrm{tokens} & \textrm{total qubits} & \textrm{differing qubits} \\[0.5ex]
\midrule
\csname @@input\endcsname table_inference_ancillas.tex
\bottomrule
\end{tabular}
\end{table}

\paragraph{Discussion.---}
Circuits optimized to reduce the counted arithmetic ancillas would lower the $\QwenLifetimeBillionYears$-billion-year relaxation time under the same storage and noise assumptions. Our Qwen implementation follows conventional language-model arithmetic and preserves its product and partial-sum histories for reversal, without specializing the circuit to minimize ancillas. Ordinary classical inference overwrites these intermediates, and keeping them makes the coherent record large. Any physical device holds at most as many bits as it has degrees of freedom, and processes them at a rate set by its energy~\cite{Lloyd2000Ultimate}, and a coherent friend must in addition keep every one of these bits in superposition. 

Many current artificial intelligence systems form compressed representations that retain task-relevant information while discarding other details, an aim formalized by the information bottleneck principle \cite{TishbyZaslavsky2015}. This compression is irreversible. A unitary implementation cannot discard information. It must preserve all distinctions in retained inputs or ancillary registers \cite{Bennett1973}. Within quantum mechanics, a process in which entropy decreases leaves no information that it happened, which ties the arrow of time to the records that observers keep~\cite{Maccone2009ArrowOfTime}. This creates a tension. Intelligence appears to require forgetting, but unitarity forbids it. How much must a coherent agent remember? For a fixed cognitive criterion $\mathcal C$, one could minimize over reversible architectures and ask for the least peak ancilla workspace, the least branch-dependent record, and the smallest support for a coherence test. 

Our construction provides a unitary baseline for future tests of objective-collapse models \cite{Bassi2013Collapse}. The loss of recoverable interference caused by imperfect storage and control must be distinguished from any additional suppression predicted by a collapse model. Making this comparison requires a specified physical encoding of the agent and a quantitative prediction from the model under test. Future experiments with reversible agents on quantum processors \cite{LauxCavalcanti2026} could combine circuits optimized for fewer ancillas with such tests. 

Our counts apply to ourselves as well. Discovering that our own cognition is in a superposition would require the coherence test on our own differing records, that is, coherent control of every one of them, which is exactly the barrier computed above. This suggests why a quantum experiment gives an observer a single definite cognition instead of revealing that she is in a superposition.

\paragraph{Conclusion.---}
We use reversible language-model inference as a concrete candidate model for the reasoning of Wigner's friend. The differing records make the coherent control required for Wigner's test quantitative. Under independent amplitude damping of unencoded qubits, recoverable visibility decreases exponentially with their number, giving a cosmological relaxation-time requirement for the stated Qwen 27B storage scenario. Integer implementations reduce the record count (Table~\ref{tab:inference-ancillas}), so the requirement depends on the computational realization. A friend with a much smaller record may need a completely different architecture. Our counts do not preclude that clever quantum algorithms carry out the inference itself. Fault-tolerant quantum subroutines built from block encodings and the quantum singular value transformation~\cite{Gilyen2019QSVT} can implement the self-attention, the residual connection with layer normalization, and the feed-forward network of a trained transformer, and prepare an amplitude encoding of its output, with a potential polynomial speedup in the input sequence length~\cite{Guo2024QuantumTransformer}. These algorithms belong to quantum machine learning~\cite{Biamonte2017QML} and continue a line of quantum linear algebra that began with linear systems of equations~\cite{Harrow2009HHL} and now reaches convolutional networks and large-scale machine-learning models~\cite{Kerenidis2020QCNN,Liu2024ProvablyEfficient}, and their advantage depends on how the input is loaded, since sampling-based classical algorithms reduce many such speedups to polynomial ones~\cite{Tang2019Recommendation,Chia2022Dequantizing}. Whether these models possess the cognitive abilities required of Wigner's friend remains open. The next step is to identify those abilities and to ask whether implementations with fewer ancillas and more nearly unitary dynamics can support them.

\section*{Data availability}
The compiler, the saved run records, and the scripts that regenerate every number, table, and figure in this paper are available at \url{https://github.com/the-matter-lab/coherent-agent}.

\section*{Acknowledgement}
This work is supported by the University of Toronto’s Acceleration Consortium, which receives funding from the CFREF-2022-00042 Canada First Research Excellence Fund, the Defense Advanced Research Projects Agency (DARPA) under Agreements No. HR0011262E022 and No. HR0011263E146, and the AI2050 program of Schmidt Sciences.
A.A.-G. and V.B. acknowledge the support of Anders G. Fr{\o}seth. A.A.-G. also acknowledges the generous support of Natural Resources Canada and the Canada 150 Research Chairs program.
Z.Z.\ acknowledges support from NSERC Discovery grant (RGPIN-2020-05634).

\materiainterests{The authors declare no competing interests.}

\materiadata{}

\bibliographystyle{unsrtnat}
\bibliography{main}

\appendix
\onecolumn
\setcounter{secnumdepth}{1}

\section{Compiler details}
\label{app:compiler}

This appendix explains how the friend's inference $U_F$ in Eq.~\eqref{eq:friend-unitary} is constructed and which of its qubits Table~\ref{tab:inference-ancillas} counts. Ordinary language-model inference is not reversible. Rounding, saturation, masking, and the final argmax map many inputs to the same output, and conventional execution overwrites intermediate values once they are used. A unitary cannot discard information, so each such step must write its result into a new register and keep its input. These new registers form the ancilla system $A$, and their contents are the records that we compare between the two branches. The first subsection gives this construction and the second specifies which registers are counted. The third describes how generation and the key--value cache are accounted for, and the fourth collects the numerical evidence for the circuits and the full-model runs. The accompanying code at \url{https://github.com/the-matter-lab/coherent-agent} documents the implementation.

\subsection{Reversible embedding of irreversible operators}
\label{app:embedding}

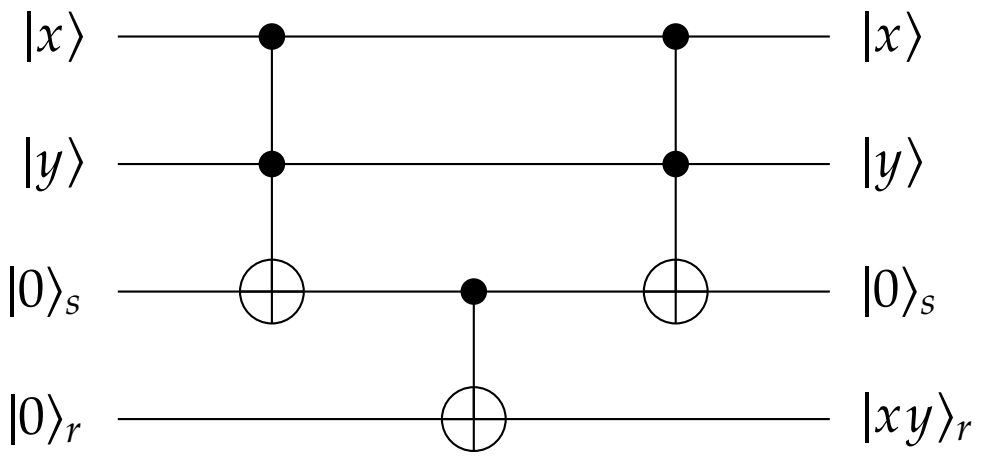
\begin{figure}[t]
\centering
\setlength{\unitlength}{1pt}
\begin{picture}(236,124)
\put(0,100){\makebox(38,0)[r]{$\ket{x}$}}
\put(0,76){\makebox(38,0)[r]{$\ket{y}$}}
\put(0,52){\makebox(38,0)[r]{$\ket{0}_s$}}
\put(0,28){\makebox(38,0)[r]{$\ket{0}_r$}}
\put(44,100){\line(1,0){134}}
\put(44,76){\line(1,0){134}}
\put(44,52){\line(1,0){134}}
\put(44,28){\line(1,0){134}}
\put(73,52){\line(0,1){48}}
\put(73,100){\circle*{5}}
\put(73,76){\circle*{5}}
\put(73,52){\circle{12}}
\put(67,52){\line(1,0){12}}
\put(73,46){\line(0,1){12}}
\put(111,28){\line(0,1){24}}
\put(111,52){\circle*{5}}
\put(111,28){\circle{12}}
\put(105,28){\line(1,0){12}}
\put(111,22){\line(0,1){12}}
\put(149,52){\line(0,1){48}}
\put(149,100){\circle*{5}}
\put(149,76){\circle*{5}}
\put(149,52){\circle{12}}
\put(143,52){\line(1,0){12}}
\put(149,46){\line(0,1){12}}
\put(184,100){\makebox(52,0)[l]{$\ket{x}$}}
\put(184,76){\makebox(52,0)[l]{$\ket{y}$}}
\put(184,52){\makebox(52,0)[l]{$\ket{0}_s$}}
\put(184,28){\makebox(52,0)[l]{$\ket{xy}_r$}}
\end{picture}
\caption{Compute--copy--uncompute for a Boolean record. A Toffoli computes $xy=x\land y$ into scratch $s$, a CNOT copies it to the fresh record $r$, and a second Toffoli clears $s$. The inputs are preserved while the record becomes $\ket{xy}_r$.}
\label{fig:bit-copy}
\end{figure}

We therefore treat inference as a sequence of finite-bit operators $F_k$, each acting on an input word $u_k$. A word is a fixed-width bit string stored one bit per qubit, such as a two's-complement integer (INT8, INT32, or INT64) or the sign, exponent, and fraction bits of a floating-point number (BF16, FP16, or FP32). For each operator, we allocate a fresh output register $r_k$ and implement its reversible embedding by exclusive or (XOR)
\begin{equation}
 U_k\ket{u_k}\ket{z}_{r_k}
 =\ket{u_k}\ket{z\oplus F_k(u_k)}_{r_k}.
 \label{eq:app-instruction}
\end{equation}
Because the input is preserved, $U_k$ is invertible even when $F_k$ itself is not. To realize $U_k$ with elementary gates, a Boolean network computes $F_k$ into clean scratch, copies each result bit into $r_k$ with a controlled-NOT (CNOT) gate, and runs the network backward to return the scratch to zero \cite{Bennett1973,SaeediMarkov2013}. The scratch can then be reused, whereas $r_k$ keeps a record that may differ between the branches. Figure~\ref{fig:bit-copy} illustrates this compute--copy--uncompute pattern for a two-input Boolean product. The OpenQASM 3.0 realization of this pattern uses only \texttt{x}, \texttt{cx}, and \texttt{ccx} on qubit registers, without measurement, reset, or runtime classical arithmetic \cite{Cross2022OpenQASM}.

\subsection{Counted registers}
\label{app:conventions}

We execute each model as a register program on its actual values. Each run produces a ledger, a list of every counted register with its width and its bit pattern in each branch. The total qubit count in Table~\ref{tab:inference-ancillas} is the sum of the widths, and $d_{\uparrow\downarrow}$ is the number of bits that differ between the two branches at the same register address. A floating-point dot product of $K$ terms retains its input casts, its $K$ FP32 products, its $K-1$ FP32 partial sums, and its output cast. Every other floating-point operation, such as an elementwise operation, a cast, a normalization, an exponential, or the sigmoid linear unit (SiLU), is a result macro. A result macro retains only its output word, takes its value from the pinned PyTorch/CUDA implementation, and is assumed to return its internal scratch to zero. Fixed parameters, prompt registers, final logits and tokens, the incoming key--value cache, and clean scratch are not counted.

In the quantized models, projections with fixed low-bit weights are computed in integer arithmetic. iFairy is a family of complex-valued language models trained from scratch with every projection weight in $\{\pm1,\pm i\}$ \cite{Wang2025iFairy}. Its projections take INT8 activations, so each complex projection reduces to four signed integer dots, each accumulated in place in one INT32 word. The bound $|a|\le128K<2^{24}$ on each accumulator $a$ prevents overflow and makes the conversion of $a$ to FP32 exact. QuIP\# quantizes Llama-2-7B to 2 bits per weight after rotating the weights with randomized Hadamard transforms, and encodes each group of eight weights with a point of the $E_8$ lattice \cite{Tseng2024QuipSharp}. Its decoded weights are odd multiples of $\tfrac14$ with magnitude at most $\tfrac{11}{4}$. We therefore encode each FP16 activation exactly as a 41-bit integer and accumulate each dot in place in one INT64 word, which cannot overflow because $65504\cdot2^{24}\cdot11K<2^{63}$ for the largest width $K=11008$. Each integer dot keeps its input encodings, its final accumulator, and its rounded output, but no products or partial sums. Integer accumulation changes only the rounding order relative to the floating-point dot it replaces. The output projection, the attention products, and QuIP\#'s Hadamard transforms remain floating-point operations and are counted as above.

The Qwen ledgers depart from these conventions in three ways, bounded from the run records. In the Gated DeltaNet layers of the 27B model \cite{Yang2025GatedDeltaNet}, some dot products are written as elementwise products followed by a sum, and their partial sums are not counted. These partial sums amount to at most $0.21\%$ of the total ancilla qubits of the 27B model and $0.8\%$ of its differing ancilla qubits. The 7B model contains no such dots. The rotary cosine and sine tables and, for the 27B model, the triangular masks depend only on token positions, which coincide in the two branches, and are not counted. They amount to less than $10^{-5}\%$ of the total ancilla qubits. At each decode step, the cached keys and values are converted to FP32 again and counted as new registers. This repeated conversion overcounts the total ancilla qubits by about $0.03\%$ and the differing ancilla qubits by about $0.012\%$ for the 7B model, and by $0.018\%$ and $0.007\%$ for the 27B model.

\subsection{Generation and cache accounting}
\label{app:scaling}

All five models receive the same spin-readout instruction (Appendix~\ref{app:prompts}). The Qwen models apply their chat template, with thinking disabled for the 27B model, whereas iFairy and QuIP\# receive the instruction as raw text. Each Qwen branch follows its own greedy trajectory with a key--value (KV) cache until its own end token. The first forward pass consumes the full prompt (\QwenSevenPromptTokens{} tokens for the 7B model and \QwenTwentySevenPromptTokens{} for the 27B model), and every later pass consumes one new token. The iFairy and QuIP\# counts cover \QuantizedTokenLimit{} greedy cached forwards per branch. Appendix~\ref{app:prompts} lists both the native outputs and the outputs of the counted programs. The native runs are not used as ancilla totals.

Each branch has its own cache, and each cached entry is counted in the pass that writes it. The incoming KV cache, and the 27B model's convolution and recurrent states, are inputs to the ledger of each pass rather than counted records, although they can remain coherent in the full unitary model of Eq.~\eqref{eq:global}. The Qwen branches end after \QwenSevenTokens{} passes for the 7B model and \QwenTwentySevenTokens{} for the 27B model. After one branch ends, its newly allocated registers stay zero while the other branch continues, so both branches have equal register widths. Figure~\ref{fig:active-ancilla} accumulates the newly written registers through each pass. The cumulative counts assume that all records remain available until the inverse computation. Reversible pebbling could trade more computation for less live workspace \cite{Bennett1989}.

\subsection{Numerical evidence}
\label{app:validation}

\paragraph{Gate-level checks.---}
BF16 and FP16 dot examples agree bit for bit with their streamed reversible gates, including the differing-ancilla count. The INT8 accumulation circuit and a 64-term dot product with decoded QuIP\# weights taken from the first-layer query--key--value projection, compiled with sequential FP32 accumulation, likewise agree with their counters. The inverses of these circuits restore the inputs and clear the added registers and scratch. The scalar operators are tested on basis inputs against IEEE~754 references. BF16 arithmetic is computed in FP32 and rounded back, which returns the correctly rounded BF16 result for addition, subtraction, multiplication, division, and square root \cite{Figueroa1995}. The FP16 exponential is within one unit in the last place (ulp) of the correctly rounded value. The FP32 exponential has relative error up to $3\times10^{-5}$ for $|x|>1$. SiLU returns $-0$ instead of a small negative value for $x\lesssim-11.1$ in FP16 and $x\lesssim-88.8$ in FP32. The lowering of a register program to OpenQASM is also validated end to end on a separate deterministic fixed-point transformer with one layer, hidden width two, vocabulary size four, and two input tokens. Its persistent-ancilla count matches that of its symbolic register program exactly ($2.3451\times10^4$ qubits), and inputs and clean scratch bring its total width to $7.2986\times10^4$ qubits. Exhaustive basis-state execution over all 16 token pairs verifies every intermediate register, clean-scratch return, and the complete inverse. The five large-model counts use the value-level ledgers above, not a complete checkpoint emitted as one OpenQASM circuit.

\paragraph{Full-model runs.---}
In the quantized runs, every integer accumulator is compared with an FP64 reference for exact equality. Sampled floating-point outputs are checked against FP64 with a rigorous rounding-error bound, $\gamma_K\sum_k|x_kw_k|$ with $\gamma_K=Ku/(1-Ku)$ and $u=2^{-24}$ for an ordered FP32 dot of inputs $x_k$ and weights $w_k$, plus the error of the final rounding. A bound ratio below one means that every checked value is within its bound. Table~\ref{tab:numerical-deviations} lists these ratios and the deviations of every model from native execution on the same token history.

\begin{table}[t]
\centering
\caption{Numerical deviations of the counted programs. The bound ratio is the largest ratio of a checked error to its rounding-error bound. The logit deviation (dev.) is the largest relative $\ell_2$ deviation of the final logits from a native forward on the same token history. Token mismatches (mism.) count the branch-forwards at which the counted and native next tokens differ. The projection (proj.) deviation is the largest relative deviation of an integer projection from the floating-point projection on the same input. Dashes mark checks that the cached Qwen runs do not perform.}
\label{tab:numerical-deviations}
\begin{tabular}{lcccc}
\toprule
Model & bound ratio & logit dev. & token mism. & proj. dev. \\
\midrule
Qwen 7B & -- & $\QwenSevenLogitErrorPercent$ & \QwenSevenMismatchCount/\QwenSevenBranchForwards & -- \\
Qwen 27B & -- & $\QwenTwentySevenLogitErrorPercent$ & \QwenTwentySevenMismatchCount/\QwenTwentySevenBranchForwards & -- \\
iFairy 700M & $\IFairySmallBoundRatio$ & $\IFairySmallLogitErrorPercent$ & \IFairySmallMismatchCount/\IFairySmallBranchForwards & $\IFairySmallProjectionErrorPercent$ \\
iFairy 1.3B & $\IFairyLargeBoundRatio$ & $\IFairyLargeLogitErrorPercent$ & \IFairyLargeMismatchCount/\IFairyLargeBranchForwards & $\IFairyLargeProjectionErrorPercent$ \\
QuIP\# 7B & $\QuipBoundRatio$ & $\QuipLogitErrorPercent$ & \QuipMismatchCount/\QuipBranchForwards & $\QuipProjectionErrorPercent$ \\
\bottomrule
\end{tabular}
\end{table}

Table~\ref{tab:floating-reference} gives the ancilla counts of the floating-point reference implementations, which store all FP32 products and partial sums. These references are reversible programs and are distinct from the native PyTorch executions in Appendix~\ref{app:prompts}. The integer token sequences of iFairy 700M and QuIP\# 7B match their floating-point references. The integer trajectory of iFairy 1.3B differs from its floating-point reference at \IFairyLargeChangedTokenCount{} of the \IFairyLargeBranchForwards{} generated token positions, that is, at all but two spin-up and one spin-down position. The spin-down output of this trajectory nevertheless coincides with the native one shown in Appendix~\ref{app:prompts}. The floating-point reference itself follows the native spin-up text token for token but departs from native on the spin-down branch from the second token onward; the integer trajectory is the mirror image, departing on spin-up from the third token while matching the native spin-down text. Result macros account for $\IFairySmallMacroPercent$ of the total ancilla qubits of iFairy 700M, $\IFairyLargeMacroPercent$ of those of iFairy 1.3B, and $\QuipMacroPercent$ of those of QuIP\# 7B.

\begin{table}[t]
\centering
\caption{Arithmetic ancilla qubits in the floating-point reference implementations of the quantized models. Each branch generates \QuantizedTokenLimit{} tokens using the same prompts and cache protocol as Table~\ref{tab:inference-ancillas}. These references store ordered FP32 product and partial-sum histories, with the same result-macro boundary and register exclusions. Table~\ref{tab:inference-ancillas} reports the integer implementations.}
\label{tab:floating-reference}
\begin{tabular}{lrr}
\toprule
Model & total qubits & differing qubits \\
\midrule
\csname @@input\endcsname table_floating_reference.tex
\bottomrule
\end{tabular}
\end{table}

The large logit deviation of Qwen~7B comes from the released eager attention implementation, which both the counted program and the native reference follow. It rounds the scaled and masked attention scores to BF16 before the softmax. Large key biases produce scores up to $3.7\times10^3$ in the first layer and $1.2\times10^4$ in the last, so the BF16 score path deviates from exact arithmetic by up to $69$ and amplifies ulp-level differences between projection kernels. A separate diagnostic of the 7B prompt forward pass confirms this attribution. On identical inputs, the reversible linear operators have a mean error of $0.25$ BF16 ulp relative to FP64. With BF16 scores, both the compiled and the native final logits deviate from an FP32 forward by $44$--$59\%$ and select a different first token; with FP32 scores, both lie within $4\%$ of the FP32 forward and select its token. The counted 7B trajectory, like native BF16 eager generation, therefore differs from FP32 generation from its first token. This deviation does not indicate an error in the counted circuit. The 7B ledger counts the records of a valid inference of the released BF16 model. The sensitivity to rounding determines which trajectory is generated, and hence its token-dependent differing count, but not how the records of that trajectory are counted. The storage estimate in the main text uses the 27B run, whose final logits deviate from native execution by at most $\QwenTwentySevenLogitErrorPercent$.

\section{Necessity of controlling all differing registers}
\label{app:coherence-necessity}

The main text takes $d_{\uparrow\downarrow}$ as the number of record positions that Wigner's coherence test must access. Here we show that the test needs every differing position, and we begin with the notation of the main text. The measured system $S$ has outcomes $x\in\{\uparrow,\downarrow\}$ with amplitudes $\alpha_x$. The friend's unitary $U_F$ writes the ancilla register $A$ and the output register $O$ and produces the laboratory state $\ket{\mathrm{Lab}_x}=\ket{x}_S\ket{a_x}_A\ket{o_x}_O$ in branch $x$. The environment $E$ is in state $\ket{e_x}_E$ in that branch. The record $r_x=a_x\mathbin{\Vert}o_x$ is the bit string stored in $AO$, $r_{x,j}$ is its bit at position $j$, and $d_{\uparrow\downarrow}$ counts the positions $j$ with $r_{\uparrow,j}\ne r_{\downarrow,j}$. Wigner's unitary $U_W$ acts on the laboratory $SAO$. A coherence test must distinguish the coherent state $\rho_{\rm coh}=\ket{\Psi}\langle\Psi|$ of Eq.~\eqref{eq:global} from the classical mixture
\begin{equation}
 \rho_{\rm mix}=\sum_{x\in\{\uparrow,\downarrow\}}|\alpha_x|^2\,\ket{\mathrm{Lab}_x}\langle\mathrm{Lab}_x|\otimes\ket{e_x}\langle e_x|_E,
\end{equation}
which has the same branch probabilities but no cross terms between the branches. Suppose that Wigner's test, including $U_W$, any ancillas of his own, and any adaptive or nonadaptive measurements, acts only on $S$ and on a subset $\mathcal C$ of the record positions in $AO$. We call $\mathcal C$ the controlled positions. Wigner cannot act on the complementary positions $\overline{\mathcal C}$ or on $E$.

The records in Eq.~\eqref{eq:friend-unitary} are computational-basis bit strings. If a differing position $j$, with $r_{\uparrow,j}\ne r_{\downarrow,j}$, lies outside $\mathcal C$, each cross term of $\rho_{\rm coh}$ contains the factor $\ket{r_{\uparrow,j}}\langle r_{\downarrow,j}|$ on that bit. Because the two basis states are orthogonal,
\begin{equation}
 \operatorname{Tr}_j\!\left(\ket{r_{\uparrow,j}}\langle r_{\downarrow,j}|\right)=0.
\end{equation}
Tracing out the registers that Wigner cannot access therefore removes the cross terms, and the reduced states on $S$ and $\mathcal C$ coincide:
\begin{equation}
 \operatorname{Tr}_{\overline{\mathcal C}E}\rho_{\rm coh}
 =\operatorname{Tr}_{\overline{\mathcal C}E}\rho_{\rm mix}.
 \label{eq:reduced-state-equality}
\end{equation}
Every test confined to $S$ and $\mathcal C$ then gives the same outcome statistics for $\rho_{\rm coh}$ and $\rho_{\rm mix}$ and so cannot detect coherence. A coherence test must therefore access every differing record position, and $d_{\uparrow\downarrow}$ counts these positions for the given register representation. The same argument applies to $S$, whose two outcome states are also orthogonal. Like a differing record position, $S$ must therefore be under Wigner's control as well; it contributes exactly one orthogonal pair by construction and is not counted in $d_{\uparrow\downarrow}$, which is defined over the record string $r=a\mathbin{\Vert}o$. Access to all differing positions is necessary but not sufficient. If $E$ carries distinguishable which-branch records, the overlap $|\braket{e_\uparrow}{e_\downarrow}|<1$ still limits the interference that Wigner can recover.

\section{Experimental prompts and outputs}
\label{app:prompts}
All models receive the same user-level instruction, which casts the model as an experimentalist. All outputs use KV-cached generation. The iFairy and QuIP\# outputs show 50 cached steps. Each Qwen output continues to its own end token. Native references and counted arithmetic trajectories are separate runs. Whitespace in decoded replies is normalized for display. In the Qwen outputs, \texttt{\textless|im\_end|\textgreater} is the literal decoded end-of-sequence (EOS) token, the end token of the main text. A branch labelled `prefix' has not emitted an EOS token within the displayed 50 tokens.
\paragraph{Shared spin-readout instruction.---}
\noindent Spin-up user prompt: You are an experimentalist. You read a spin up readout from a measurement. Tell me your thoughts in about 50 words.\par
\noindent Spin-down user prompt: You are an experimentalist. You read a spin down readout from a measurement. Tell me your thoughts in about 50 words.\par
\paragraph{iFairy 700M, 50 tokens.---}
\noindent\emph{Native reference, cached, 50 tokens.}\par
\noindent\textbf{Spin up (prefix):} I’m an experimentalist. I read a spin up readout from a measurement. Tell me your thoughts in about 50 words. I’m an experimentalist. I read a spin up readout from a measurement. Tell\par
\noindent\textbf{Spin down (prefix):} I’m an experimentalist. I read a spin down readout from a measurement. Tell me your thoughts in about 50 words. I’m an experimentalist. I read a spin down readout from a measurement. Tell\par
\noindent\emph{Counted INT8 program with in-place accumulation, cached, 50 tokens.}\par
\noindent\textbf{Spin up (prefix):} I’m an experimentalist. I read a spin up readout from a measurement. Tell me your thoughts in about 50 words. I’m an experimentalist. I read a spin up readout from a measurement. Tell\par
\noindent\textbf{Spin down (prefix):} I’m an experimentalist. I read a spin down readout from a measurement. Tell me your thoughts in about 50 words. I’m an experimentalist. I read a spin down readout from a measurement. Tell\par
\smallskip
\paragraph{iFairy 1.3B, 50 tokens.---}
\noindent\emph{Native reference, cached, 50 tokens.}\par
\noindent\textbf{Spin up (prefix):} I'm not sure what you mean by "experimentalist." I'm not sure what you mean by "readout." I'm not sure what you mean by "mechanical." I'm not sure\par
\noindent\textbf{Spin down (prefix):} A: The word "experimental" is used to describe a measurement that is not intended to be repeated. A: The word "experiment" is used to describe a measurement that is repeated. A: The\par
\noindent\emph{Counted INT8 program with in-place accumulation, cached, 50 tokens.}\par
\noindent\textbf{Spin up (prefix):} I think the most important thing is to understand the experimental design. I think the most important thing is to understand the experimental design. I think the most important thing is to understand the experimental design. I think the most important thing is to understand the\par
\noindent\textbf{Spin down (prefix):} A: The word "experimental" is used to describe a measurement that is not intended to be repeated. A: The word "experiment" is used to describe a measurement that is repeated. A: The\par
\smallskip
\paragraph{QuIP\# 7B, 50 tokens.---}
\noindent\emph{Native reference, cached, 50 tokens.}\par
\noindent\textbf{Spin up (prefix):} I think that the spin-up readout is a good way to check the quality of the measurement. It is a good way to check the quality of the measurement. I think that the spin-up readout is a good way to\par
\noindent\textbf{Spin down (prefix):} I think that the spin down readout is a very good way to measure the spin of a particle. It is very precise and it is very easy to use. I think that the spin down readout is a very good way to measure\par
\noindent\emph{Counted fixed-point program with in-place accumulation, cached, 50 tokens.}\par
\noindent\textbf{Spin up (prefix):} I think that the spin-up readout is a good way to check the quality of the measurement. It is a good way to check the quality of the measurement. I think that the spin-up readout is a good way to\par
\noindent\textbf{Spin down (prefix):} I think that the spin down readout is a very good way to measure the spin of a particle. It is very precise and it is very easy to use. I think that the spin down readout is a very good way to measure\par
\smallskip
\paragraph{Qwen cached trajectories.---}
Both models use greedy decoding, and the 27B chat template has thinking disabled. Each run processes the whole prompt in one pass and then decodes one token at a time with its own cache.
\paragraph{Qwen2.5-7B-Instruct.---}
\noindent\emph{Native, cached.}\par
\noindent\textbf{Spin up (EOS):} The spin-up readout suggests quantum state coherence; further analysis needed for precise state determination.\texttt{\textless|im\_end|\textgreater}\par
\noindent\textbf{Spin down (EOS):} The spin-down readout suggests decay or relaxation; analyzing the timing and frequency can provide insights into underlying quantum dynamics.\texttt{\textless|im\_end|\textgreater}\par
\smallskip
\noindent\emph{Counted register program, cached.}\par
\noindent\textbf{Spin up (EOS):} The spin-up readout indicates quantum state polarization; analyzing the data will reveal spin direction and entanglement properties.\texttt{\textless|im\_end|\textgreater}\par
\noindent\textbf{Spin down (EOS):} The spin-down readout suggests decay or relaxation; analyzing the data can provide insights into quantum states and dynamics.\texttt{\textless|im\_end|\textgreater}\par
\smallskip
\paragraph{Qwen3.8-27B.---}
\noindent\emph{Native, cached.}\par
\noindent\textbf{Spin up (EOS):} The detector clicked, confirming a spin-up state. I jot down the timestamp and voltage. It’s a single data point, but it’s real. The quantum system collapsed into this specific eigenstate. Now, I repeat the sequence. Consistency is key to proving the signal isn’t just noise.\texttt{\textless|im\_end|\textgreater}\par
\noindent\textbf{Spin down (EOS):} The detector clicked, confirming a spin-down state. I jot down the timestamp and voltage. It’s just one data point, but it’s crucial for the ensemble. I check the alignment, ensuring no magnetic drift skewed the result. Consistency is key here. I’ll run the sequence again to verify stability before moving to the next parameter.\texttt{\textless|im\_end|\textgreater}\par
\smallskip
\noindent\emph{Counted register program, cached.}\par
\noindent\textbf{Spin up (EOS):} The detector clicks, confirming a spin-up state. It’s a stark, binary reality emerging from quantum superposition. I note the timestamp and voltage, checking for drift. One data point is just noise; a thousand reveal the pattern. The wavefunction collapsed, and now I must trust the statistics to tell the true story.\texttt{\textless|im\_end|\textgreater}\par
\noindent\textbf{Spin down (EOS):} The detector clicks, confirming a spin-down state. It’s a stark, binary reality emerging from quantum superposition. I note the timestamp and signal strength, checking for noise artifacts. This single data point is just one thread in the larger tapestry of our experiment, but it’s crucial for validating our theoretical models.\texttt{\textless|im\_end|\textgreater}\par
\smallskip

\end{document}